\documentclass[aps,preprintnumbers,floats, prd, onecolumn, longbibliography, nofootinbib]{revtex4-2}

\usepackage{graphicx}
\usepackage{dcolumn}
\usepackage{bm}
\usepackage{amsmath}
\usepackage{amsthm}
\usepackage{multirow}
\usepackage{enumerate}
\usepackage{amsfonts}
\usepackage{ifthen}
\usepackage{psfrag}
\usepackage{slashed}
\usepackage{hyperref}
\usepackage{gensymb}
\usepackage[utf8]{inputenc}
\usepackage{color}
\usepackage{subfigure}
\usepackage{ulem}
\usepackage[utf8]{inputenc}
\usepackage{float}

\begin{document}

\title{A Spherical M\"ossbauer Scheme for Proper Acceleration and Gravitational Wave}

\author{Yanshiqi Wang$^{1}$}
\author{Yugen Lin$^{2}$}
\email{linyugen@itp.ac.cn}
\author{Yu Gao$^{3}$}
\author{Huaqiao Zhang$^{3,4}$}

\affiliation{$^1$ Guilin University of Technology, Guilin, Guangxi, 541004, China}
\affiliation{$^2$ Institute of Theoretical Physics, Chinese Academy of Sciences, Beijing, 100190, China}
\affiliation{$^3$ Institute of High Energy Physics, Chinese Academy of Sciences, Beijing 100049, China}
\affiliation{$^4$ University of Chinese Academy of Sciences, Beijing 101408, China}

\begin{abstract}
We consider a static M\"ossbauer detector scheme with a spherical layout in the absence of a constant background gravity field. On-resonance detectors can respond to effective metric perturbations such as the system's own acceleration and passing-by gravitational waves. Photon frequency shift due to proper accelerations of the apparatus and incident gravitational waves are calculated. The spherical geometry makes the frequency shifts accessible as a specific spatial absorption pattern. We make an assessment of the setup's relative sensitivity to accelerations and GWs, and show that the signal patterns are distinguishable between proper linear acceleration, on/off-axis rotation and gravitational plane wave scenarios.
\end{abstract}

\maketitle

\section{Introduction}
\label{sec:intro}
The M\"ossbauer effect permits recoil-free gamma radiation and resonant absorption~\cite{Mossbauer:1958wsu,Mossbauer2}. This recoil-free component can retain the narrow linewidth associated with the nuclear excited-state lifetime, which make their spectral sensitive to small energy differences~\cite{RN3402}. The small energy mismatch between the emitted photon and the absorbing transition can then produce an appreciable change in resonant transmission, allowing nuclear resonance to serve as a sensitive frequency reference.

The choice of nuclear transition is important to such measurements~\cite{MEDC}. Alongside the widely used 14.4-keV resonance of $^{57}$Fe, the narrow 93.3-keV resonance of $^{67}$Zn has been employed in
gravitational redshift experiments~\cite{KATILA198151,Potzel1992,Ikonen1991}.
Long-lived isomers such as $^{109}$Ag have also motivated experimental searches for exceptionally narrow gamma-ray resonances ~\cite{Alpatov:2007LF,Bayukov:2009Ag}.
In practice, temperature-dependent second-order Doppler shifts
~\cite{PhysRevLett.4.274}, distributions of hyperfine interactions~\cite{RANCOURT199185}, and finite absorber thickness
\cite{MARGULIES1961131} can shift or broaden the observed resonance. Precision redshift measurements have also demonstrated the
importance of controlling residual motion and solid-state effects~\cite{Potzel1992}. Therefore, The usefulness of a narrow nuclear transition depends on both its intrinsic width and the experimental conditions.

Gravitational redshift was among the earliest applications of this sensitivity~\cite{Gonser1981,Hentschel_review}. Following the proposal to use nuclear resonance for a terrestrial redshift measurement \cite{PhysRevLett.3.439}, Pound and Rebka used the $^{57}$Fe resonance to measure the
gravitational frequency shift~\cite{Pound:1960zz}. Subsequent measurements by Pound, Snider, etc, improved the
comparison with the predicted redshift~\cite{Pound:1964zz,Pound:1965zz,Cranshaw_1964}.
Experiments with rotating systems extended these investigations to relativistic frequency shifts in accelerated motion~\cite{PhysRevLett.4.165,Kundig1963}, while differential M\"ossbauer comparisons were used in null-redshift tests involving
nuclei in different chemical environments~\cite{Vucetich:1988uw,DeFrancia:1992em}. The effect of gravitational waves has also been studied in Doppler tracking~\cite{Estabrook1975,Hellings:1981xc}. These measurements establish nuclear resonance as a means of comparing photon frequencies between spatially separated emission and absorption events.

In our recent work~\cite{Gao:2023ggo}, we proposed a stationary M\"ossbauer scheme to probe gravitational waves using an ambient gravitational field to convert a gravitational-wave-induced frequency shift into a displacement of the resonant absorption region. Following our work, M\"ossbauer spectroscopy has also been proposed as a probe of axion and ultralight scalar dark matter through time-dependent shifts of nuclear transition energies~\cite{Liu:2025kug,Zhang:2025rta}. Nuclear spin systems have also been proposed for high-frequency gravitational wave detection, exploiting nuclear magnetic resonance to enhance their response to the incident wave~\cite{Liang:2025vfv}.

In this work, we apply the frequency shift to the measurement of proper acceleration for the first time. In an accelerating frame, the rate of proper time depends on position. A photon exchanged between a source and an absorber therefore exhibit a frequency shift even when the background spacetime is flat. For weak acceleration, the frequency shift is proportional to the projection of the acceleration onto the source--absorber separation. Considering a source at the center of a spherical absorber array, this dependence produces an angular variation of the resonance condition. The corresponding absorption distribution provides a spectroscopic observable of the acceleration.

Our analysis follows the two physical effects.
We first derive the acceleration-induced frequency shift in Rindler coordinates and connect it to the angular resonance profile and the integrated photon-counting response. We then introduce a weak gravitational wave, transform its metric perturbation into the same coordinates, and calculate the additional frequency shift. The resulting expression relates the local spectroscopic measurement to both the accelerating background and the gravitational wave sampled along the photon trajectory. Appendix derives the same result in inertial coordinates, where we show that the two treatments are physically equivalent. We adopt the metric convention $(+,-,-,-)$ and set $c=1$ in the derivations, restoring factors of $c$ where indicated.

\section{Acceleration-induced frequency shift}
\label{sect:accel}

We take the unperturbed spacetime to be flat and describe the
accelerating apparatus using Rindler coordinates.
For acceleration along the $X$ direction, the transformation from
inertial coordinates $(T,X,Y,Z)$ to comoving coordinates
$(t',x',y',z')$ is
\begin{equation}
    T=\left(\frac{1}{a}+x'\right)\sinh(at'),
    \qquad
    X=\left(\frac{1}{a}+x'\right)\cosh(at'),
    \qquad
    Y=y',
    \qquad
    Z=z'.
    \label{eq:coordinate_transformation}
\end{equation}
The corresponding line element is
\begin{equation}
    ds^2
    =
    (1+ax')^2dt'^2-dx'^2-dy'^2-dz'^2.
    \label{eq:rindler_metric}
\end{equation}
For an arbitrary acceleration direction, the time component
is $g_{00}^{(0)}=(1+\vec a\cdot\vec r')^2$. The relevant frequency comparison is between the source and absorber. Although the metric is stationary, the relation between coordinate time and proper time varies across the apparatus.
The timelike Killing vector
$\xi_K^\mu=(1,0,0,0)$ ensures that
$\ell_0=\ell_\mu\xi_K^\mu$ is conserved along a photon null geodesic,
where $\ell^\mu=dx^\mu/d\lambda$.
For a static Rindler observer,
\begin{equation}
    u^\mu
    =
    \left(
        \frac{1}{\sqrt{g_{00}^{(0)}}},0,0,0
    \right),
    \qquad
    f=\ell_\mu u^\mu
    =
    \frac{\ell_0}{1+\vec a\cdot\vec x'}.
    \label{eq:static_frequency}
\end{equation}

For emission at $E$ and absorption at $D$, Eq.~\eqref{eq:static_frequency}
gives the exact background relation
\begin{equation}
    \frac{f_D}{f_E}
    =
    \sqrt{\frac{g_{00}^{(0)}(E)}{g_{00}^{(0)}(D)}}
    =
    \frac{1+\vec a\cdot\vec x_E'}
         {1+\vec a\cdot\vec x_D'}.
    \label{eq:static_frequency_ratio}
\end{equation}
This is the acceleration-induced redshift expressed in the comoving frame. It corresponds to the kinematic effect: in inertial coordinates, the frequency of the source and absorber are measured at two different velocities, which is actually the Doppler effect. In the weak-acceleration regime,
$|\vec a\cdot\vec x'|\ll1$, the frequency shift becomes
\begin{equation}
    \frac{\Delta f}{f_E}
    \simeq
    -\vec a\cdot\Delta\vec x',
    \qquad
    \Delta\vec x'=\vec x_D'-\vec x_E'.
    \label{eq:static_frequency_shift}
\end{equation}
Restoring $c$, its spectroscopic consequence is
\begin{equation}
    \frac{\delta E}{E_0}
    =
    \frac{\Delta f}{f_E}
    \simeq
    -\frac{\vec a\cdot\Delta\vec x'}{c^2}.
    \label{eq:static_energy_shift}
\end{equation}
The  energy shift is small on the relativistic scale
$a|\Delta\vec x'|/c^2$, but its effect on resonant absorption is controlled by its size relative to the much narrower nuclear resonance. This distinction is the basis of the proposed
spectroscopic acceleration measurement.

\begin{figure}[!htbp]
\includegraphics[scale=0.6]{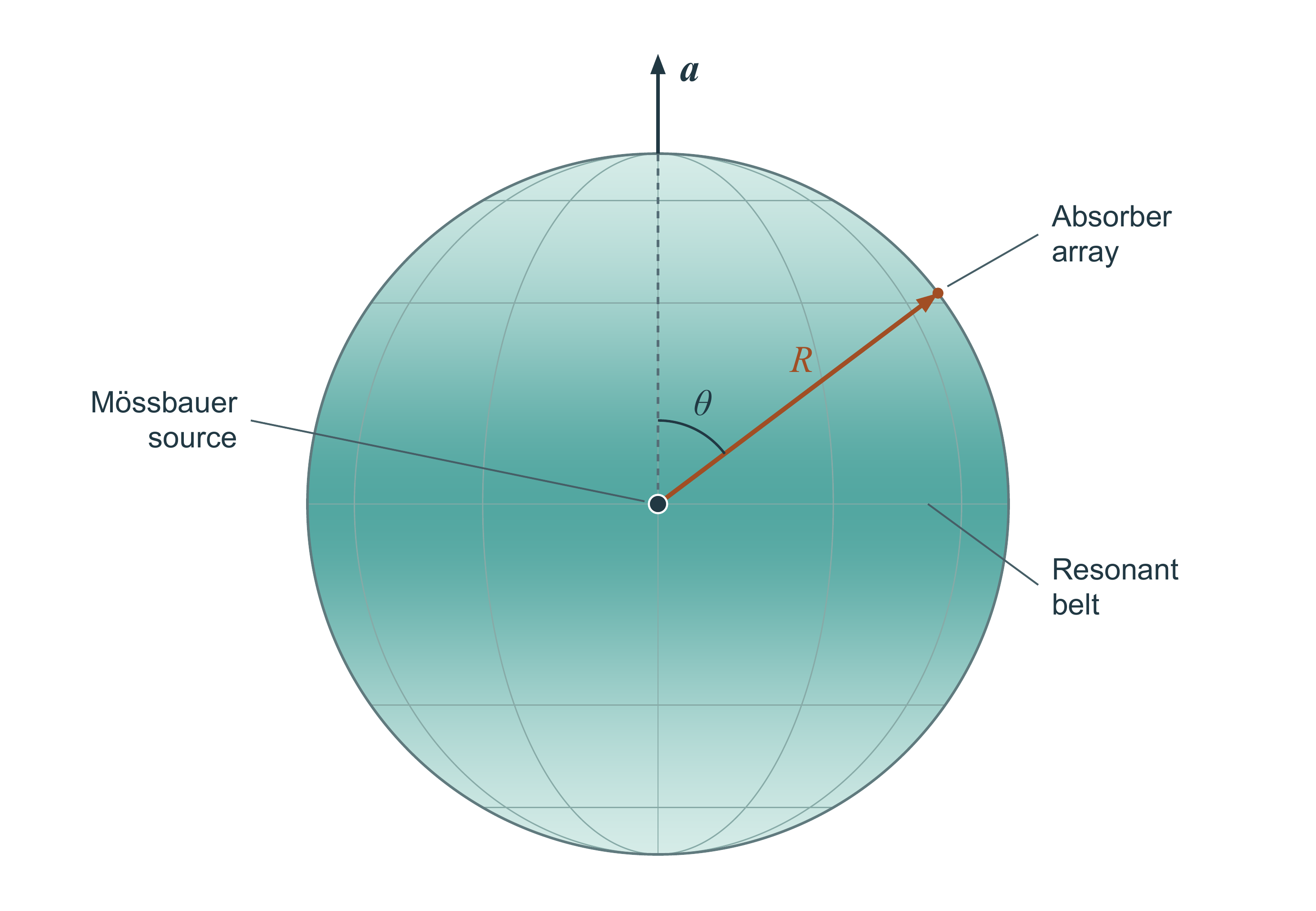}
\caption{Schematic of the spherical  M\"ossbauer accelerometer. A central Mössbauer source emits a gamma ray toward an absorber on a sphere of radius $R$. The brown arrow shows the photon path at a polar angle $\theta$ relative to the proper acceleration $\mathbf a$. The cyan shade indicates the intensity of resonance absorption. The resonance absorption is the strongest at the equator and gradually decreases towards the poles.}
\label{fig:illustration}
\end{figure}

Consider a source at the center of a spherical absorber array of radius $R$, with the source and absorbers matched to resonance in the unaccelerated reference configuration. The source supplies the same emission-energy reference for all radial baselines. Taking the acceleration as the polar
axis, $\vec a\cdot\hat R=a\cos\theta$, and
Eq.~\eqref{eq:static_energy_shift} gives
\begin{equation}
    \delta E(\theta)
    =
    -\frac{E_0aR}{c^2}\cos\theta.
    \label{eq:spherical_energy_shift}
\end{equation}
Photons traveling toward the positive and negative acceleration
directions experience the opposite frequency shift. The response of the array follows from comparing this directional energy shift with the absorption linewidth. We use the normalized
Lorentzian factor
\begin{equation}
    P(\delta E)
    =
    \frac{\Delta^2}{(\delta E)^2+\Delta^2},
    \qquad
    \Delta=4.2\Gamma_0,
    \label{eq:absorption_profile}
\end{equation}
where $\Gamma_0$ is the natural linewidth, $\Delta$ is the width at half maximum. As the acceleration increases, absorption is reduced in different directions scaled with $|\cos\theta|$, while the equatorial region remains close to resonance. The initially uniform resonance therefore develops into a belt approximately perpendicular to the acceleration. Its orientation encodes the acceleration axis, and its angular extent depends on the acceleration magnitude. The Schematic illustration of M\"ossbauer accelerometer is shown in Fig.~\ref{fig:illustration}.

Let $\sigma$ denote the incident photon flux per unit area,
$f_s$ the recoil-free fraction, and $\epsilon$ the absorption
efficiency. Within this counting model, the resonance-induced
count deficit accumulated over $T_{\rm obs}$ is
\begin{equation}
    \frac{\Delta N}{T_{\rm obs}}
    =
    \int
    \sigma f_s\epsilon
    \frac{\Delta^2}{[\delta E(\theta)]^2+\Delta^2}\,dA.
    \label{eq:counting_integral}
\end{equation}
Here the absorber performs the energy discrimination, and
$\Delta N$ describes the photons removed from the transmitted count by resonance. The counter is used to measure this absorption contrast.

For a sphere surface,
$dA=R^2\sin\theta\,d\theta\,d\phi$, and the angular integral gives
\begin{align}
    \frac{\Delta N}{T_{\rm obs}}
    &=
    2\pi\sigma f_s\epsilon R^2
    \int_0^\pi
    \frac{\Delta^2\sin\theta\,d\theta}
    {(E_0aR/c^2)^2\cos^2\theta+\Delta^2}
    \nonumber\\
    &=
    \frac{4\pi\sigma f_s\epsilon R\Delta c^2}{E_0a}
    \arctan\left(\frac{E_0aR}{c^2\Delta}\right).
    \label{eq:spherical_counting_result}
\end{align}
This expression describes the reduction of the total resonant absorption as different parts of the array become detuned. The integrated count retains information about the acceleration magnitude, while the angular distribution contains the axis information.

To specify the statistical
resolution of the acceleration measurement, let source rate $\dot{N}_\gamma=\sigma \times 4 \pi R^2$ be the
baseline count rate and $\eta$ the transmission factor. The background count and Poisson criterion are respectively
\begin{equation}
    B
    =
    \dot{N}_\gamma T_{\rm obs} \eta,
    \qquad
    \frac{S}{\sqrt B}
    =
    \frac{\Delta N}
    {\sqrt{\dot{N}_\gamma T_{\rm obs}} \eta}
    \gtrsim3.
    \label{eq:counting_significance}
\end{equation}
This criterion estimates the visibility of the resonant count deficit.

Next we estimate the magnitude of detectable acceleration. Let $r=\dot{N}_\gamma \eta$ denote the detected count rate. The expected count over an observation time $T \equiv T_{\rm obs}$ is then $B = rT$. $\Delta N(0)=B f_s \epsilon $ is the count deficit due to resonant absorption at zero
acceleration. Eq.~\eqref{eq:spherical_counting_result} then takes the form
\begin{equation}
  \Delta N(a) = B f_s \epsilon  \frac{\arctan x}{x},
  \qquad
  x \equiv \frac{E_0  a  R}{c^2 \Delta},
\end{equation}
As the acceleration increases, the resonant count deficit decreases. The corresponding increase in the transmitted count relative to the zero-acceleration reference is
\begin{equation}
  S_a \equiv \Delta N(0) - \Delta N(a)
      = B f_s \epsilon \left(1 - \frac{\arctan x}{x}\right).
\end{equation}
We assume that the zero-acceleration reference has been calibrated. Using the Poisson criterion in Eq.~\eqref{eq:counting_significance} and expanding for $x \ll 1$, we obtain
\begin{equation}
  \frac{S_a}{\sqrt{B}}
  = f_s \epsilon \sqrt{rT} \left(1 - \frac{\arctan x}{x}\right)
  \simeq \frac{f_s \epsilon \sqrt{rT}}{3}\,x^2 .
\end{equation}
Setting $S_a/\sqrt{B} = 3$ gives the expected $3\sigma$ threshold
\begin{equation}
  a
  \simeq
  \frac{3 c^2 \Delta}{E_0 R \sqrt{f_s \epsilon}\,(rT)^{1/4}} .
\end{equation}

For the ${}^{109}\mathrm{Ag}$ transition, following the parameters adopted in Ref.~\cite{Gao:2023ggo}, we take
$E_0 = 88\,\mathrm{keV}$, $\Gamma_0 = 2.3 \times 10^{-17}\,\mathrm{eV}$, and $\Delta = 4.2\,\Gamma_0$. The recoil-free emission fraction $f_s=0.05$ and the resonant absorption fraction $\epsilon=0.8$ give $f_s \epsilon = 0.04$. For a ${}^{109}\mathrm{Cd}$ source with an activity of $10^{11}\,\mathrm{Bq}$, we take an $88\,\mathrm{keV}$ photon yield $0.0366$ per decay and a transmission factor $e^{-2}$~\cite{KOSSERT20061031}, these values give $r = 4.95 \times 10^8\,\mathrm{s}^{-1}$. The resulting acceleration sensitivity is
\begin{equation}
      a
      \simeq 1.28 \times 10^{-6}\,\mathrm{m/s^{2}}
        \left( \frac{1\,\mathrm{m}}{R} \right)
        \left( \frac{0.04}{f_s \epsilon} \right)^{1/2}
        \left( \frac{4.95 \times 10^8\,\mathrm{s}^{-1}}{r} \right)^{1/4}
        \left( \frac{1\,\mathrm{h}}{T} \right)^{1/4}.
\end{equation}
The $T^{-1/4}$ scaling relation arises from the  transmission count is proportional to $a^2$ in the limit of weak acceleration.

\section{Frequency shift in a rotating frame}
\label{sec:rotating-frame}

We consider the same spherical absorber array in flat spacetime, rotating with angular velocity $\Omega$ about an axis through its center. The source is at rest on the axis, and each absorber is fixed to the rotating shell of radius $R$. Let $\theta$ denote the polar angle measured from the rotation axis. An absorber at $\theta$ is a
distance $\rho_D = R\sin\theta$ from the axis. Let $(T,\rho,\Phi,z)$ be inertial cylindrical coordinates, with the $z$ axis along the rotation axis. The line element is
\begin{equation}
  ds^2 = c^2\,dT^2 - d\rho^2 - \rho^2\,d\Phi^2 - dz^2 .
\end{equation}
Introducing the rotating coordinates $t=T$ and $\phi=\Phi-\Omega T$
gives
\begin{equation}
  ds^2 =
  \left(c^2-\Omega^2\rho^2\right)dt^2
  - 2\Omega\rho^2\,dt\,d\phi
  - d\rho^2 - \rho^2\,d\phi^2 - dz^2 .
  \label{eq:rotating-metric}
\end{equation}
For an observer fixed to the apparatus, $\rho$, $\phi$, and $z$ are
constant. Its proper time therefore satisfies
\begin{equation}
  \frac{d\tau}{dt}
  = \sqrt{1-\frac{\Omega^2\rho^2}{c^2}} .
  \label{eq:rotating-clock}
\end{equation}
In particular, $t$ coincides with the proper time at the center of source. The frequency shift is similar with the case of linear acceleration. The frequency ratio at emission $E$ and
absorption $D$ is
\begin{equation}
  \frac{f_D}{f_E}
  = \frac{(dt/d\tau)_D}{(dt/d\tau)_E}
  = \sqrt{\frac{g_{00}(E)}{g_{00}(D)}}
  = \frac{1}{\sqrt{1-\Omega^2R^2\sin^2\theta/c^2}} .
  \label{eq:rotating-frequency-ratio}
\end{equation}

Defining $\Delta f_{\rm rot}=f_D-f_E$, we obtain, for $\Omega R\ll c$,
\begin{equation}
  \frac{\Delta f_{\rm rot}}{f_E}
  \simeq \frac{\Omega^2R^2}{2c^2}\sin^2\theta.
  \label{eq:rotating-frequency-shift}
\end{equation}
The photon is blueshifted in the absorber rest frame. Eq.~\eqref{eq:rotating-frequency-shift} gives a distinct angular pattern across the shell. The shift vanishes at the poles, reaches its maximum at the equator. For comparison, the frequency shift from linear acceleration, $-\boldsymbol{a}\cdot\boldsymbol{R}/c^2$, vanishes at the equator, reaches its maximum at the poles. If the source and absorbers are tuned to resonance at rest, rotation thus preserves resonance at the poles and produces the largest detuning at the equator.

Generally, we can allow the rotation axis to be displaced from the center of the spherical array. The source remains at the center of the sphere, and
the source and absorbers rotate together with constant angular velocity $\Omega$. Let $b$ denote the perpendicular distance from the source to the rotation axis, and we have $b>R$. Similarly, the frequency ratio at emission E and absorption D is

\begin{equation}
  \frac{f_D}{f_E}
  =
  \left(
    \frac{1-\Omega^2 b^2/c^2}
         {1-\Omega^2 \rho_D^2/c^2}
  \right)^{1/2},
  \label{eq:off-axis-frequency-ratio}
\end{equation}
where $\rho_D$ is the perpendicular distance from the absorber to the rotation axis,
\begin{equation}
  \rho_D^2
  = b^2 + 2bR\sin\theta\cos\phi + R^2\sin^2\theta .
  \label{eq:off-axis-radius}
\end{equation}
Equations~\eqref{eq:off-axis-frequency-ratio}
and~\eqref{eq:off-axis-radius} give the exact frequency shift across the shell. In the limit $\Omega(b+R)\ll c$, the frequency shift $\Delta f_{\rm rot}/f_E=(f_D-f_E)/f_E$ becomes
\begin{align}
  \frac{\Delta f_{\rm rot}}{f_E}
  &\simeq \frac{\Omega^2}{2c^2}\left(\rho_D^2-b^2\right)
  \notag\\
  &= \frac{\Omega^2 bR}{c^2}\sin\theta\cos\phi
   + \frac{\Omega^2 R^2}{2c^2}\sin^2\theta .
  \label{eq:off-axis-shift}
\end{align}

Let $\boldsymbol b=b\hat{\boldsymbol r}$ point from the rotation axis to the source $E$, and let $\boldsymbol R$ point from the source to the absorber. The source has centripetal acceleration $\boldsymbol{a}_E=-\Omega^2 b\,\hat{\boldsymbol{r}}$, and the frequency shift can become
\begin{equation}
  \frac{\Delta f_{\rm rot}}{f_E}
  \simeq
  -\frac{\boldsymbol{a}_E\cdot\boldsymbol{R}}{c^2}
  +\frac{\lvert\boldsymbol{\Omega}\times\boldsymbol{R}\rvert^2}{2c^2}.
  \label{eq:off-axis-decomposition}
\end{equation}
The first term has the same form as the shift derived for linear acceleration, which treats the centrifugal field as uniform across the apparatus and equals to its local value $\boldsymbol a_E$ at the center. The second term represents the variation of the centrifugal field across the sphere. At fixed $\Omega$, it depends only on the transverse separation between the source and the absorber. When $b=0$, the source lies on the rotation axis, its centripetal acceleration vanishes, and the second term alone reproduces the frequency shift for rotation about the center of the sphere.

We then estimate the rotational acceleration sensitivity using the same counting
model as in Sec.~II.  For a rotation axis outside the sphere, $b>R$, we characterize the
sensitivity by the centripetal acceleration of the source, $a_E=\Omega^2 b$. Averaging the squared frequency shift over the spherical absorber array gives
\begin{equation}
\left\langle
\left(\frac{\Delta f_{\rm rot}}{f_E}\right)^2
\right\rangle_{\rm sph}
=
\frac{1}{3}\left(\frac{a_E R}{c^2}\right)^2
\left[1+\frac{2}{5}\left(\frac{R}{b}\right)^2\right].
\end{equation}
Applying the $3\sigma$ counting criterion in the weak-detuning limit, we obtain
\begin{equation}
a_{E}
\simeq 1.28\times10^{-6}\,\mathrm{m/s^{2}}
\left(\frac{1\,\mathrm{m}}{R}\right) \left( \frac{0.04}{f_s \epsilon} \right)^{1/2}
        \left( \frac{4.95 \times 10^8\,\mathrm{s}^{-1}}{r} \right)^{1/4}
        \left( \frac{1\,\mathrm{h}}{T} \right)^{1/4}
\left[1+\frac{2}{5}\left(\frac{R}{b}\right)^2\right]^{-1/2}.
\label{eq:external_rotation_sensitivity}
\end{equation}
For $b\gg R$, the centrifugal field is nearly uniform across the array. The frequency shift then has the same angular dependence as that produced by a linear acceleration of magnitude $a_E$, and
Eq.~\eqref{eq:external_rotation_sensitivity} recovers the linear acceleration sensitivity. The case $b=0$ requires a separate calculation because the source lies
on the rotation axis and $a_E$ vanishes. In this
case $\Delta f_{\rm rot}/f_E =(\Omega^2R^2/2c^2)\sin^2\theta$,  using $\langle\sin^4\theta\rangle_{\rm sph}=8/15$, we find
the corresponding sensitivity is $a \simeq 2.03\times10^{-6}\,\mathrm{m/s^{2}}$.

\section{Frequency shift in the presence of a gravitational wave}
\label{sect:wGW}

The accelerating background establishes a stationary spatial
dependence of the source--absorber frequency comparison.
We now introduce a weak gravitational wave and calculate the
additional change in photon frequency during propagation.
The distinction between the two contributions is reflected in the photon dynamics: the background conserves $\ell_0$, whereas the time-dependent metric perturbation drives its evolution.

Consider a plus-polarized plane wave propagating along the $Z$ direction. In Transverse-Traceless (TT) gauge,
\begin{equation}
    G_{\alpha\beta}
    =
    \eta_{\alpha\beta}+h_{\alpha\beta}^{\rm TT},
    \qquad
    h_{\alpha\beta}^{\rm TT}
    =
    \operatorname{diag}(0,h_+,-h_+,0),
    \qquad
    h_+(u)=h_+(T-Z)=h_0 \cos{(\omega T-\omega Z)},
    \label{eq:inertial_gw_metric}
\end{equation}
with $|h_0|\ll1$.
The perturbation need to be expressed in the Rindler coordinates. Applying
Eq.~\eqref{eq:coordinate_transformation},
\begin{equation}
    h_{\mu\nu}^{(R)}
    =
    \frac{\partial X^\alpha}{\partial x'^\mu}
    \frac{\partial X^\beta}{\partial x'^\nu}
    h_{\alpha\beta}^{\rm TT}.
    \label{eq:gw_transformation}
\end{equation}
For $\rho=1+ax'$, the nonvanishing components are
\begin{align}
    h_{00}^{(R)}
    &=
    \rho^2\sinh^2(at')\,h_+(u),
    &
    h_{01}^{(R)}=h_{10}^{(R)}
    &=
    \rho\sinh(at')\cosh(at')\,h_+(u),
    \nonumber\\
    h_{11}^{(R)}
    &=
    \cosh^2(at')\,h_+(u),
    &
    h_{22}^{(R)}
    &=
    -h_+(u),
    \label{eq:transformed_gw_components}
\end{align}
where
\begin{equation}
    u=T-Z
    =
    \frac{\rho}{a}\sinh(at')-z'.
    \label{eq:retarded_time}
\end{equation}
The total metric is
$g_{\mu\nu}=g_{\mu\nu}^{(0)}+h_{\mu\nu}^{(R)}$.

\begin{figure}[t]
\includegraphics[scale=0.55]{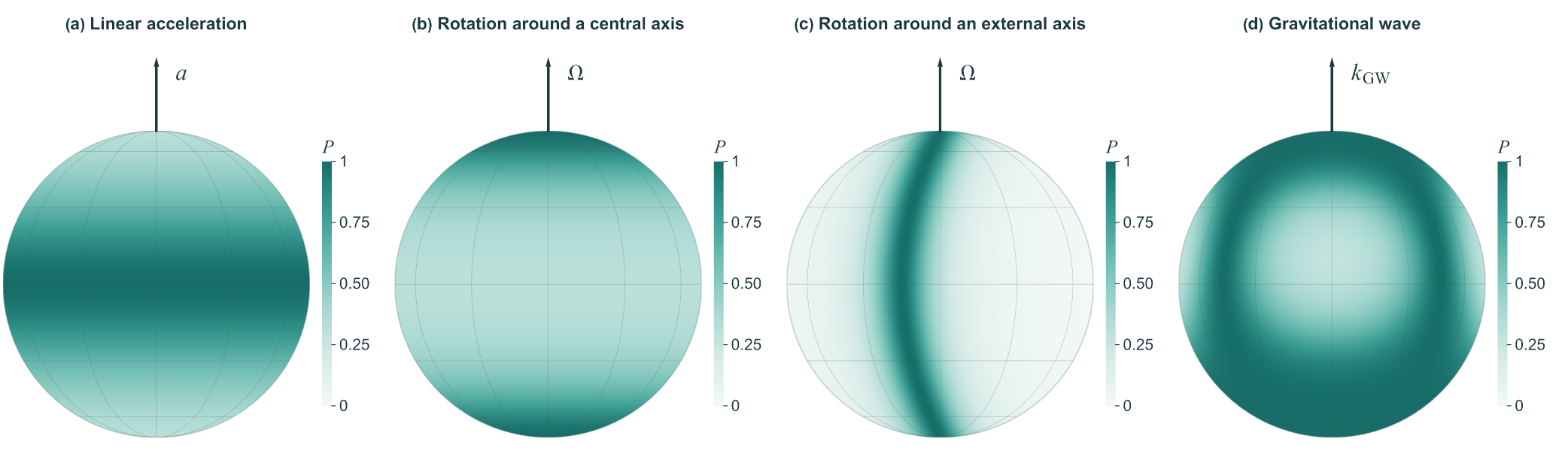}
\caption{Angular distribution of normalized resonant absorption on the spherical shell. The color bars show the resonant absorption strength $P=\Delta^2/[(\delta E)^2+\Delta^2]$, with the darkest shade denoting exact resonance ($P=1$).
(a) represents linear acceleration, (b) is rotation about an axis through the source,  (c) rotation about an external axis at distance $b=2R$ from the source,
(d) represents response to a gravitational wave with $\omega R/c=\pi$, and $\omega t=\pi$. The arrows indicate the directions of linear acceleration in (a), angular velocity in (b) and (c), and gravitational wave in (d).}
\label{fig:angular_absorption}
\end{figure}

The time and mixed components in
Eq.~\eqref{eq:transformed_gw_components} arise from expressing
the same wave in an accelerating coordinate system.
They are all determined by the single polarization amplitude
$h_+$ and do not introduce additional polarizations. The covariant photon geodesic equation is
\begin{equation}
    \frac{d\ell_\mu}{d\lambda}
    =
    \frac12\partial_\mu g_{\alpha\beta}
    \ell^\alpha\ell^\beta.
    \label{eq:covariant_geodesic}
\end{equation}
Since the background metric is stationary, the time component
contains only the wave perturbation,
\begin{equation}
    \frac{d\ell_0}{d\lambda}
    =
    \frac12
    \frac{\partial h_{\alpha\beta}^{(R)}}{\partial t'}
    \ell^\alpha\ell^\beta.
    \label{eq:time_component_geodesic}
\end{equation}
This equation expresses the propagation effect directly: a time-dependent geometry changes the photon quantity that was conserved in the stationary background.

For the background null condition,
$\rho^2(\ell^0)^2-\sum_i(\ell^i)^2=0$.
Writing $\ell^i=\rho\ell^0n^i$, with
$\sum_i(n^i)^2=1$, define
\begin{equation}
    \hat\ell^\mu=(1,n^1,n^2,n^3),
    \qquad
    h(t',\vec x')
    =
    \hat\ell^\alpha\hat\ell^\beta
    h_{\alpha\beta}^{(R)}(t',\vec x').
    \label{eq:projected_perturbation}
\end{equation}
The scalar $h$ is the perturbation projected onto the photon
propagation direction. It incorporates the directional dependence of the wave contribution to frequency shift.

We work under the conditions $|ax'|\ll1$ and $|at'|\ll1$. Along the background photon trajectory,
\begin{equation}
    \frac{du}{dt'}
    =
    \rho\left[
        \cosh(at')+n^1\sinh(at')-n^3
    \right]
    \simeq
    1-n^3
    =
    1-\cos\theta_{\rm GW}.
    \label{eq:retarded_time_derivative}
\end{equation}
Here $\theta_{\rm GW}$ is the angle between the photon and
gravitational-wave propagation directions.
At the retained order, the projected perturbation can be treated
as a function of $u$, giving
\begin{equation}
    \frac{\partial h}{\partial t'}
    \simeq
    \frac{1}{1-\cos\theta_{\rm GW}}
    \frac{dh}{dt'}.
    \label{eq:partial_total_derivative}
\end{equation}
The angular factor is from the rate at which the photon samples the gravitational wave phase. A partial time derivative at fixed position and a derivative along the moving photon are different
operations.

Using $d\lambda=dt'/\ell^0$, integration of
Eq.~\eqref{eq:time_component_geodesic} gives
\begin{equation}
    \frac{\ell_0(D)}{\ell_0(E)}
    \simeq
    1+\frac12
    \int_{t_E'}^{t_D'}
    \frac{\partial h}{\partial t'}\,dt'
    =
    1+
    \frac{h_D-h_E}{2(1-\cos\theta_{\rm GW})}.
    \label{eq:wave_vector_ratio}
\end{equation}
Although this result is written as an endpoint difference, it represents the integrated effect of the evolving perturbation along the null trajectory. The emission and absorption events generally sample different wave phases. To  retain the joint order, the local frequency is
$f\simeq\ell_0/(1+\vec a\cdot\vec x')$.
The direct normalization correction from $h_{00}^{(R)}$ carries
the additional factor $\sinh^2(at')$ which is beyond this order.
The frequency ratio is therefore
\begin{equation}
    \frac{f_D}{f_E}
    \simeq
    \frac{1+\vec a\cdot\vec x_E'}
         {1+\vec a\cdot\vec x_D'}
    \left[
        1+
        \frac{h_D-h_E}{2(1-\cos\theta_{\rm GW})}
    \right].
    \label{eq:combined_frequency_ratio}
\end{equation}
The background factor compares the endpoint proper-time rates,
while the second factor describes the change of $\ell_0$ during
propagation. Expanding and omitting the mixed ${\cal O} (ah)$ term
gives
\begin{equation}
    \frac{\Delta f}{f_E}
    \simeq
    -\vec a\cdot\Delta\vec x'
    +
    \frac{h_D-h_E}{2(1-\cos\theta_{\rm GW})}.
    \label{eq:combined_frequency_shift}
\end{equation}
Restoring $c$, the total energy shift is
\begin{equation}
    \frac{\delta E_{\rm total}}{E_0}
    =
    \frac{\Delta f}{f_E}
    \simeq
    -\frac{\vec a\cdot\Delta\vec x'}{c^2}
    +
    \frac{h_D-h_E}{2(1-\cos\theta_{\rm GW})}.
    \label{eq:combined_energy_shift}
\end{equation}
For constant acceleration, the first term establishes a stationary angular detuning. The gravitational wave supplies a time-dependent contribution whose angular dependence involves both the tensor projection and the phase sampled along each trajectory.

The first term in Eq.~\eqref{eq:combined_energy_shift} is the same as the acceleration-induced frequency shift derived in Eq.~\eqref{eq:static_energy_shift}. Setting $\boldsymbol{a}=0$ leaves the pure gravitational wave contribution. $\hat{\ell}^\mu =\bigl(1,\, \sin\theta_{\rm GW}\cos\phi_{\rm GW},\, \sin\theta_{\rm GW}\sin\phi_{\rm GW},\, \cos\theta_{\rm GW}\bigr)$ is the
propagation vector of the photon, folding $\hat{\ell}^\mu$ and $h^{\mu\nu}$, the shift induced by gravitational wave can be written as

\begin{equation}
      \frac{\Delta f_{\rm GW}}{f_E}
      =2h_0
        \cos^2\frac{\theta_{\rm GW}}{2}
        \cos 2\phi_{\rm GW}
        \sin\!\left(
          \frac{\omega R}{c}
          \sin^2\!\frac{\theta_{\rm GW}}{2}
        \right)
        \sin\!\left(
          \omega t - \frac{\omega R}{c}
          \cos^2\!\frac{\theta_{\rm GW}}{2}
        \right).
  \label{eq:pure-gw-frequency-shift}
\end{equation}
The above result is consistent with some early works~\cite{Kaufmann1970,Grishchuk:1974,Hellings:1978vp,DeFelice:1979uu,Faraoni:1991bk}. To estimate the sensitivity to a pure gravitational wave, we consider a wave of amplitude $h_0$
and frequency $f_{\rm GW}$. We assume that the wave persists throughout the observation and $T\gg 1/f_{\rm GW}$, so that the squared frequency shift can be averaged over a wave period. Defining
$x=2\pi f_{\rm GW}R/c$, we obtain the following average over the sphere and over time:
\begin{equation}
\left\langle
\left(\frac{\Delta f_{\rm GW}}{f_E}\right)^2
\right\rangle_{{\rm sph},t}
= h_0^2 K(x),
\qquad
K(x)=
\frac{1}{6}-\frac{1}{4x^2}+\frac{\sin(2x)}{8x^3}.
\label{eq:gw_response_average}
\end{equation}
For the total transmitted count, the same weak-detuning expansion and
$3\sigma$ criterion as in Sec.~II give the amplitude sensitivity
\begin{equation}
h_{0}
\simeq
\frac{8.23\times10^{-24}}
{\sqrt{K\!\left(2\pi f_{\rm GW}R/c\right)}}\,\left( \frac{0.04}{f_s \epsilon} \right)^{1/2}
        \left( \frac{4.95 \times 10^8\,\mathrm{s}^{-1}}{r} \right)^{1/4}
        \left( \frac{1\,\mathrm{h}}{T} \right)^{1/4}.
\label{eq:gw_strain_sensitivity}
\end{equation}
In the limit $2\pi f_{\rm GW}R/c\ll1$, the response
reduces to $K(x)=x^2/30+O(x^4)$. The corresponding sensitivity is
\begin{equation}
h_{0}
\simeq 2.15\times10^{-18}
\left(\frac{1\,\mathrm{kHz}}{f_{\rm GW}}\right)
\left(\frac{1\,\mathrm{m}}{R}\right)\left( \frac{0.04}{f_s \epsilon} \right)^{1/2}
        \left( \frac{4.95 \times 10^8\,\mathrm{s}^{-1}}{r} \right)^{1/4}
        \left( \frac{1\,\mathrm{h}}{T} \right)^{1/4}.
\label{eq:gw_strain_sensitivity_long_wavelength}
\end{equation}

\section{Discussion}

A possible implementation of the spherical M\"ossbauer array is aboard a spacecraft in weightless  environment. A source at the center illuminates an absorber shell of radius $R$, with a photon counter behind each absorber to measure the transmitted photon flux. In our recent study~\cite{Gao:2023ggo}, we proposed placing absorbers and detectors on a horizontal ring and using the local gravitational
redshift to convert a GW-induced frequency shift into a vertical displacement of the resonance. In this work, we consider the spherical geometry, and the
source-to-absorber photon paths can span $4\pi$ solid angle. Each path has the same distance $R$, and the observable is the angular distribution of resonant absorption at that radius.

Figure~\ref{fig:angular_absorption} shows how the frequency shift determines the absorption pattern. The color scale gives the normalized line profile $P=1/(1+d^2)$, where $d=\delta E/\Delta$ and
$\Delta$ is the effective width at half maximum. Darker regions indicate stronger absorption and hence a larger deficit of transmitted photons. The detuning scales are chosen to be comparable to the linewidth so that the angular structure is visible. For linear acceleration (a), the frequency shift is proportional to the projection of the acceleration onto the photon path. Every equatorial path is perpendicular to the acceleration and remains exactly on resonance, producing a dark belt. Rotation about an axis through the source (b) reverses the
locations of strongest and weakest absorption. The source is on the rotation axis, whereas an absorber at polar angle $\theta$ moves at speed $\Omega R\sin\theta$. Its Doppler shift is therefore
proportional to $\sin^2\theta$. Both poles remain on resonance and form two dark caps, while the equator has the largest frequency shift and the weakest absorption. For rotation about an external axis (c), we place the axis at a distance $b=2R$ from the source, and take the same angular velocity with case (b). The shift now depends on $\rho_D^2-b^2$, where $\rho_D$ is the absorber distance from the rotation axis. Exact resonance occurs where $\rho_D=b$, since the source and absorber have equal velocity. These points lie on the intersection of the shell with a cylinder of radius $b$ about the rotation axis, which corresponds to the curved dark band in FIG.2 (c). Panel (d) shows a gravitational wave in the absence of linear acceleration or rotation. Here we take $\omega R/c=\omega t=\pi$, Eq.~\eqref{eq:pure-gw-frequency-shift} reduces to $d_{\rm GW}
\propto (1+\cos\theta)\cos^2\!\left(\frac{\pi\cos \theta}{2}\right)\cos 2\phi$. The polarization factor makes the shift vanish along $\phi=\pi/4+n\pi/2$, leaving these directions on resonance and giving a
fourfold absorption pattern.

To summarize briefly, we consider a M\"ossbauer  measurement scheme of proper acceleration in which the apparatus acceleration supplies the stationary frequency gradient and a spherical absorber array records its angular distribution. The central source and equal radial baselines allow to compare photon frequencies over the full solid angle. Proper acceleration is consequently accessible through both the total transmission and the spatial distribution of absorption: the former constrains its magnitude, while the latter identifies acceleration direction. Similarly, the rotational configurations can also clarify the physical information carried by this spatial distribution. The gravitational wave calculation extends the spectroscopic response to a time-dependent spacetime. Our spherical geometry therefore brings acceleration and gravitational wave measurements into a common experimental configuration. Our counting analysis quantifies the sensitivity of this configuration under the adopted effective linewidth and source parameters, and also identifies the spatial pattern of detector responses.

Residual acceleration of the apparatus can contribute to the source-absorber detuning in a M\"ossbauer search for gravitational waves. The characteristic angular patterns of three acceleration configurations considered in this paper provide a basis for identifying and constraining these contributions. In future M\"ossbauer experiments that search for gravitational waves through photon frequency shifts, calibration measurements performed in the absence of a gravitational-wave signal can establish the magnitude and angular dependence of each acceleration background, thereby facilitating background removal and signal extraction in future data analyses.

\begin{appendix}
\section{Derivation of frequency shift in inertial coordinates}
\label{app:inertial}

The calculation in Rindler frame attributes the background frequency shift to the position dependence of proper time rates.
An inertial description expresses the same observable through the motion of the source and absorber. For an observer fixed at Rindler position $x'$, define
$\rho=1+ax'$ and $\kappa=a/\rho$.
Its inertial worldline and four-velocity are
\begin{align}
    T&=\frac{1}{\kappa}\sinh(\kappa\tau),
    &
    X&=\frac{1}{\kappa}\cosh(\kappa\tau),
    &
    Y&=y',
    &
    Z&=z',
    &
    u^\alpha
    &=
    \left(
        \cosh(\kappa\tau),
        \sinh(\kappa\tau),
        0,0
    \right),
    \label{eq:inertial_worldline}
\end{align}
where $\tau$ is proper time and
$u^\alpha u_\alpha=1$. For a photon propagating along the positive $X$ direction,
$k^\alpha=(\omega,\omega,0,0)$ is constant in the flat background.
Its locally measured frequency nevertheless varies because
the observer four-velocity changes.
At the endpoints,
\begin{equation}
    f_E=\omega e^{-\kappa_E\tau_E},
    \qquad
    f_D=\omega e^{-\kappa_D\tau_D}.
    \label{eq:inertial_doppler}
\end{equation}
The endpoint proper times are constrained by null propagation,
$T_D-T_E=X_D-X_E$. Substituting the worldlines gives
\begin{equation}
    \frac{e^{-\kappa_D\tau_D}}{\kappa_D}
    =
    \frac{e^{-\kappa_E\tau_E}}{\kappa_E},
    \label{eq:null_endpoint_condition}
\end{equation}
and hence
\begin{equation}
    \frac{f_D}{f_E}
    =
    \frac{\kappa_D}{\kappa_E}
    =
    \frac{\rho_E}{\rho_D}
    =
    \frac{1+ax_E'}{1+ax_D'}.
    \label{eq:inertial_static_ratio}
\end{equation}
This reproduces the exact Rindler background result.
The weak-acceleration expansion gives
$\Delta f/f_E\simeq-a\Delta x'$.

We then calculate the frequency shift term when the gravitational wave exist. In the metric
$G_{\alpha\beta}=\eta_{\alpha\beta}+h_{\alpha\beta}^{\rm TT}$, the covariant photon wave vector obeys
\begin{equation}
    \frac{dk_\alpha}{d\lambda}
    =
    \frac12\partial_\alpha h_{\mu\nu}^{\rm TT}
    k^\mu k^\nu.
    \label{eq:inertial_photon_geodesic}
\end{equation}
Using
$k^\alpha\simeq\omega\hat\ell^\alpha$ with
$\hat\ell^\alpha=(1,n^1,n^2,n^3)$ and
$dT/d\lambda\simeq\omega$, the time component then integrates to
\begin{equation}
    {(k_0(D)-k_0(E))}/{\omega}
    \simeq
    \frac12
    \int_{T_E}^{T_D}
    \hat\ell^\mu\hat\ell^\nu
    \partial_T h_{\mu\nu}^{\rm TT}\,dT.
    \label{eq:inertial_frequency_integral}
\end{equation}
For the plus polarization,
$\hat\ell^\mu\hat\ell^\nu h_{\mu\nu}^{\rm TT}
=[(n^1)^2-(n^2)^2]h_+(u)$, and
$Z=Z_E+n^3(T-T_E)$, so we have
\begin{equation}
    \frac{du}{dT}
    =
    1-n^3
    =
    1-\cos\theta_{\rm GW}.
    \label{eq:inertial_retarded_time}
\end{equation}
The propagation integral becomes
\begin{align}
    \int_{T_E}^{T_D}
    \hat\ell^\mu\hat\ell^\nu
    \partial_T h_{\mu\nu}^{\rm TT}\,dT
    &=
    \frac{1}{1-\cos\theta_{\rm GW}}
    \int_{u_E}^{u_D}
    \frac{d}{du}
    \left(
        \hat\ell^\mu\hat\ell^\nu h_{\mu\nu}^{\rm TT}
    \right)du
    \nonumber\\
    &=
    \frac{h_D-h_E}{1-\cos\theta_{\rm GW}}.
    \label{eq:inertial_integrated_wave}
\end{align}
The gravitational wave contribution to the measured frequency shift is consequently
\begin{equation}
    \frac{\Delta f_{\rm GW}}{f_E}
    \simeq
    \frac{h_D-h_E}{2(1-\cos\theta_{\rm GW})}.
    \label{eq:inertial_wave_shift}
\end{equation}
Combining the two terms and restoring $c$ yields
\begin{equation}
    \frac{\Delta f}{f_E}
    \simeq
    -\frac{a\Delta x'}{c^2}
    +
    \frac{h_D-h_E}{2(1-\cos\theta_{\rm GW})}.
    \label{eq:inertial_total_shift}
\end{equation}

This agrees with the result in the Rindler frame.
The background frequency shift is described by endpoint Doppler factors in the inertial frame and by proper-time normalization in the
Rindler frame; the gravitational wave contribution describes the same propagation-induced change in either calculation.
Within the same weak-acceleration and linear-wave approximation, the two approaches give identical frequency shift, which is a gauge-invariant observable. The Rindler-frame calculation is natural for describing the collective acceleration of the apparatus, while the inertial frame is more convenient in describing the gravitational wave, and serves as a cross-check.
\end{appendix}

\vspace{1cm}
{\bf Acknowledgements}

The authors thank Mingqiu Li and Sichun Sun for helpful communications. S.W. and Y.L. thank for hospitality and support (E6545AU810) of the Institute of High Energy Physics, CAS, during the course of this study. This work is also supported in part by the National Natural Science Foundation of China (grant no. 12275278). S.W. is also partially supported by the IHEP undergraduate research program during the early stage of this work.

\bibliography{refs}

\end{document}